\documentclass[10pt,conference]{IEEEtran}

\usepackage{cite}
\usepackage{amsmath,amssymb,amsfonts}
\usepackage{graphicx}
\usepackage{booktabs}
\usepackage[caption=false,font=footnotesize]{subfig}
\usepackage{hyperref}
\hypersetup{hidelinks}
\def\BibTeX{{\rm B\kern-.05em{\sc i\kern-.025em b}\kern-.08em
    T\kern-.1667em\lower.7ex\hbox{E}\kern-.125emX}}

\newcommand{\G}{\mathbf{G}}
\newcommand{\F}{\mathbf{F}}
\newcommand{\U}{\mathbf{U}}
\newcommand{\trans}{\mathbf{T}}
\newcommand{\smin}{\operatorname{smin}_\beta}
\newcommand{\smax}{\operatorname{smax}_\beta}

\begin{document}
\AddToHookNext{shipout/foreground}{%
  \put(49bp,-740bp){\parbox[t]{514bp}{%
    \normalfont\fontsize{8}{9.4}\selectfont
    \textcopyright~2026 IEEE. Personal use of this material is permitted. Permission from IEEE must be obtained for all other uses, in any current or future media, including reprinting/republishing this material for advertising or promotional purposes, creating new collective works, for resale or redistribution to servers or lists, or reuse of any copyrighted component of this work in other works.}}%
}

\title{Intent-Aware UAV Communications for Embodied Agents via LLM-Enabled Temporal Service Specifications}

\author{
\IEEEauthorblockN{
Yuqi Ping\IEEEauthorrefmark{1},
Tianhao Liang\IEEEauthorrefmark{1},
Jie Cao\IEEEauthorrefmark{1},
Longyu Zhou\IEEEauthorrefmark{2},
Tingting Zhang\IEEEauthorrefmark{1},
Qinyu Zhang\IEEEauthorrefmark{1}}
\IEEEauthorblockA{\IEEEauthorrefmark{1}College of Informatics, Harbin Institute of Technology, Shenzhen, P. R. China}
\IEEEauthorblockA{\IEEEauthorrefmark{2}College of Computing and Artificial Intelligence, United Arab Emirates University, Al Ain, United Arab Emirates}
\IEEEauthorblockA{Email: pingyq@stu.hit.edu.cn, liangth@hit.edu.cn, caojhitsz@ieee.org, l.zhou@uaeu.ac.ae,\\ zhangtt@hit.edu.cn, zqy@hit.edu.cn}
}

\maketitle

\begin{abstract}
Embodied agents impose communication requirements whose mission dependence and temporal structure cannot be captured by static quality of service (QoS) profiles. We develop an intent-aware unmanned aerial vehicle (UAV) communication framework that uses signal temporal logic (STL) to formalize these requirements and quantify their satisfaction. An interface for natural language to STL (NL-to-STL) translation combines a large language model (LLM) with an STL task library for communication services to generate specifications that machines can interpret and the UAV can execute. We jointly optimize the UAV trajectory, bandwidth allocation, and transmit power by maximizing smooth STL robustness over the resulting system and service signals. The nonconvex problem is solved through alternating communication resource and UAV control updates. Numerical results for three representative specifications demonstrate effective coordination of UAV motion and communication resources under heterogeneous temporal service requirements, and all solutions achieve positive exact STL robustness, certifying satisfaction of the specified requirements.
\end{abstract}

\section{Introduction}
Low-altitude unmanned aerial vehicle (UAV) communication systems provide flexible aerial connectivity for ground users and are promising complements to terrestrial wireless infrastructure~\cite{mozaffari2019tutorial,liang2025satellite,liang2024codesign}. Existing studies commonly optimize predefined communication objectives, such as coverage~\cite{mozaffari2019tutorial}, energy efficiency~\cite{liang2024codesign}, throughput~\cite{zeng2026noma}, and information freshness~\cite{liang2024aoi}. Such designs are well suited to scenarios in which communication requirements can be represented by conventional performance metrics or static quality-of-service (QoS) profiles. However, the communication requirements of embodied agents are tightly coupled with physical-world perception, control, coordination, and task-oriented data delivery, making them mission dependent, temporally structured, and stage dependent. As a result, the required wireless service may vary across different stages of a mission and depend on when and how communication tasks must be fulfilled~\cite{wang2026internet}. Therefore, UAV communication design should move beyond static QoS provisioning and explicitly account for agent-side intents and their associated temporal service requirements~\cite{ping2026swarm}.

A key challenge in realizing such intent-aware service provisioning is to formalize agent-side intents in a machine-interpretable form that can be directly incorporated into UAV communication system design. Signal temporal logic (STL) provides a compact formalism for specifying temporal requirements, while its compositional syntax and robustness semantics enable multiple agent-level and system-level requirements to be jointly expressed and quantitatively evaluated. STL has been extensively studied for spatiotemporal specification and verification in control and robotics~\cite{maler2004monitoring,fainekos2009robustness,raman2014mpc}. However, applying STL to UAV communications requires domain-specific grounding in wireless service signals, such as throughput, delivered data, and rolling window service. Moreover, because embodied agents may express their communication requirements in natural language (NL), a practical interpretation interface is needed to translate agent-side service intents into UAV-executable STL specifications. Our previous work~\cite{ping2026llm} demonstrated the potential of large language models (LLMs) for translating free-form task descriptions into formal temporal specifications, motivating their use as an interpretation interface for intent-aware UAV communication service provisioning.

In this paper, we develop an intent-aware UAV communication framework for embodied agents via LLM-enabled temporal service specifications. The main contributions are:
\begin{enumerate}
    \item We develop an intent-aware UAV communication framework that maps agent-side intents into UAV-executable temporal service specifications through an LLM-enabled NL-to-STL interface and a communication-oriented STL task library, enabling temporal service requirements to be formally represented and evaluated.

    \item We formulate a joint UAV trajectory, bandwidth, and power optimization problem by maximizing smooth STL robustness, which quantitatively measures the satisfaction of temporal service specifications, and address the resulting nonconvex problem through alternating communication resource and UAV control updates.

    \item We evaluate the proposed framework under representative heterogeneous temporal service specifications. Numerical results demonstrate that the proposed method adapts UAV motion and communication resource allocation to different temporal service requirements while satisfying the corresponding STL specifications.
\end{enumerate}

\section{System Model}
\begin{figure}[h]
\centering
\includegraphics[width=1.0\columnwidth]{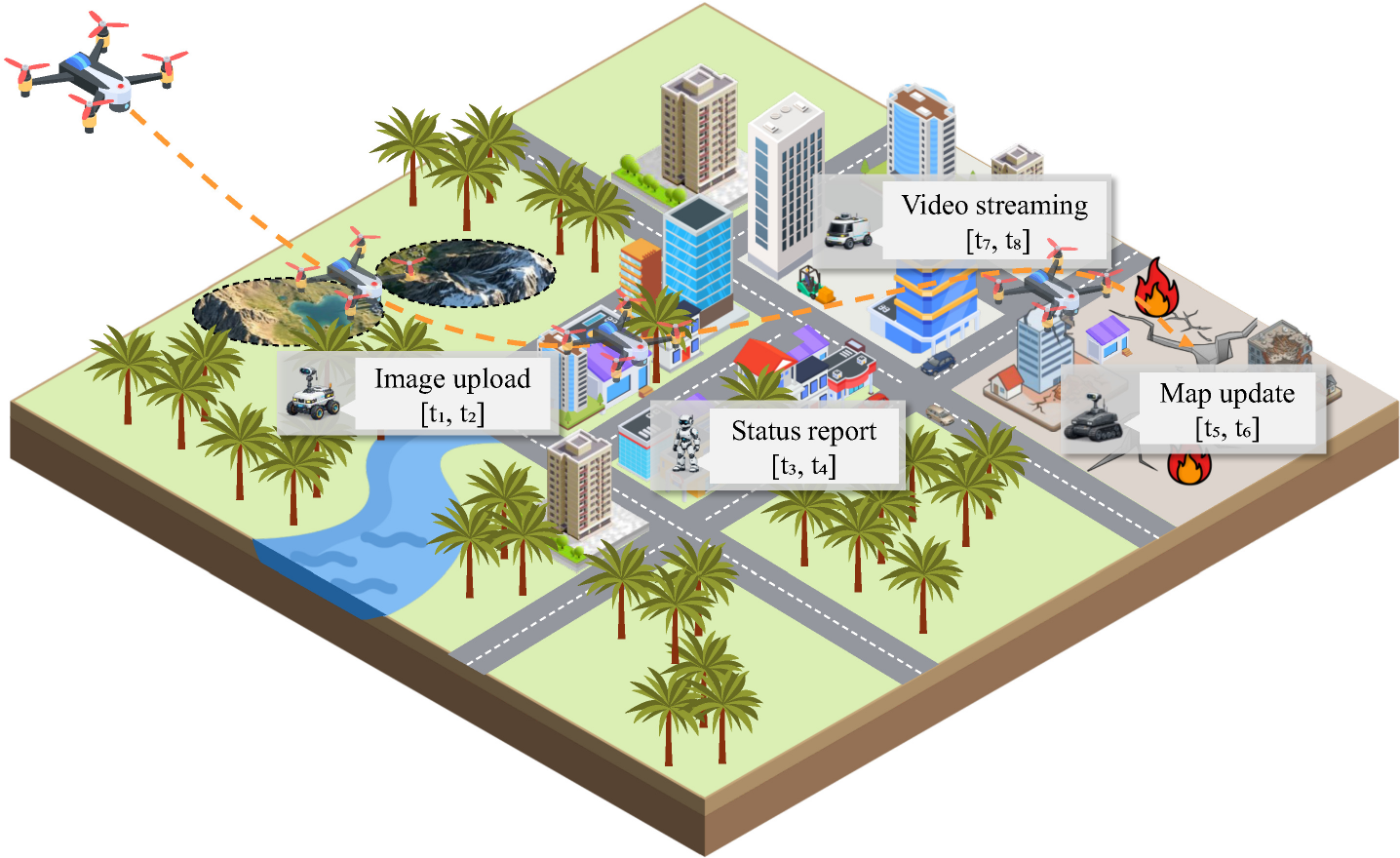}
\caption{Illustration of intent-aware UAV communications for embodied agents with different communication service intents.}
\label{fig:system_model}
\end{figure}

Fig.~\ref{fig:system_model} illustrates a UAV-assisted communications system that serves $N$ ground embodied agents over $K$ time slots of duration $\Delta t$. We use $\mathcal{I}_n$ to denote the mission-specific NL communication service intent expressed by agent $n$. The set of agent intents $\{\mathcal{I}_n\}_{n=1}^{N}$ serves as the input to the temporal service specification layer introduced in Section~III. Each ground agent is associated with a fixed three-dimensional (3-D) communication endpoint located at $\mathbf{p}_n=[p_{n,x},p_{n,y},p_{n,z}]^{\trans}\in\mathbb{R}^3$. The 3-D discrete-time UAV state is $\mathbf{x}(k)=[\mathbf{p}(k)^{\trans},\mathbf{v}(k)^{\trans}]^{\trans}\in\mathbb{R}^{6}$, where $\mathbf{p}(k)=[p_x(k),p_y(k),p_z(k)]^{\trans}\in\mathbb{R}^3$ and $\mathbf{v}(k)=[v_x(k),v_y(k),v_z(k)]^{\trans}\in\mathbb{R}^3$ denote the UAV position and velocity at slot $k$, respectively. In the considered setting, the UAV operates at a fixed altitude $H$, i.e., $p_z(k)=H$ for all $k$.

\vspace{-5pt}
\subsection{Communication Model}
At slot $k$, the UAV serves the ground agents through an orthogonal frequency-division multiple access (OFDMA) air-to-ground link. Let $\alpha_n(k)\in[0,1]$ denote the normalized bandwidth fraction allocated to agent $n$, and let $q_n(k)\ge 0$ denote the corresponding transmit-power variable over that allocated subband. The per-slot resource constraints are
\begin{equation}
\begin{aligned}
\sum_{n=1}^{N}\alpha_n(k) &\le 1,\\
0\le q_n(k) &\le \alpha_n(k)P_{\max},
\quad \forall n,
\end{aligned}
\label{eq:resource_constraints}
\end{equation}
where $\alpha_n(k)$, $q_n(k)$, and $P_{\max}$ denote the bandwidth share, transmit power, and total power budget, respectively, under the standard continuous relaxation used in UAV-enabled OFDMA design~\cite{wu2018ofdma}. The coupled power constraint imposes a proportional power-density limit over the allocated subband, so that an agent assigned zero bandwidth also receives zero transmit power. Together, the two constraints imply $\sum_{n=1}^{N}q_n(k)\le P_{\max}$.

Following~\cite{alhourani2014optimal}, the air-to-ground channel is modeled by a probabilistic link. The line-of-sight (LoS) probability is
\begin{equation}
P_n^{\mathrm{LoS}}(k) =
\frac{1}{1+a\exp\!\left(-b(\vartheta_n(k)-a)\right)},
\label{eq:plos}
\end{equation}
where $a$ and $b$ are environment-dependent constants, $\vartheta_n(k)$ is the elevation angle, and the non-line-of-sight (NLoS) probability is $P_n^{\mathrm{NLoS}}(k)=1-P_n^{\mathrm{LoS}}(k)$. The horizontal distance, 3-D distance, and elevation angle are given by
\begin{align}
 d_n^{\mathrm h}(k) &= \sqrt{(p_x(k)-p_{n,x})^2 + (p_y(k)-p_{n,y})^2}, \\
 d_n(k) &= \|\mathbf{p}(k)-\mathbf{p}_n\|, \\
 \vartheta_n(k) &= \frac{180}{\pi}\arctan\!\left(\frac{p_z(k)-p_{n,z}}{d_n^{\mathrm h}(k)}\right).
\end{align}
The average path loss is
\begin{equation}
L_n(k) =
P_n^{\mathrm{LoS}}(k)L_n^{\mathrm{LoS}}(k)
\!+\!
P_n^{\mathrm{NLoS}}(k)L_n^{\mathrm{NLoS}}(k),
\label{eq:pathloss}
\end{equation}
where
\begin{equation}
L_n^{s}(k)=\left(\frac{4\pi f_c d_n(k)}{c}\right)^2 \zeta_{s}, \qquad s\in\{\mathrm{LoS},\mathrm{NLoS}\}.
\end{equation}
Here $f_c$, $c$, and $\eta_s$ denote the carrier frequency, speed of light, and excess path loss in decibels, respectively, and $\zeta_s=10^{\eta_s/10}$ is its linear-scale factor. The achievable throughput of agent $n$ at slot $k$ is
\begin{equation}
R_n(k)
=
\alpha_n(k)B
\log_2\!\left(
1+\frac{q_n(k)g_r}{\alpha_n(k)BN_0L_n(k)}
\right),
\label{eq:rate}
\end{equation}
where $B$, $N_0$, and $g_r$ denote the total bandwidth, noise power spectral density, and receiver gain, respectively; the latter two are converted from their tabulated logarithmic values to linear scale in \eqref{eq:rate}. With $R_n(k)=0$ when $\alpha_n(k)=0$, the delivered service in slot $k$ is
\begin{equation}
s_n(k)=R_n(k)\Delta t.
\end{equation}

\subsection{UAV Mobility and Energy Model}
Let $\mathbf{u}(k)=[a_x(k),a_y(k),a_z(k)]^{\trans}\in\mathbb{R}^3$ denote the UAV acceleration input. The UAV dynamics follow the discrete-time linear time-invariant (LTI) model
\begin{equation}
\mathbf{x}(k+1)=\mathbf{A}\mathbf{x}(k)+\mathbf{B}\mathbf{u}(k),
\label{eq:lti}
\end{equation}
where
\begin{equation}
\mathbf{A}=
\begin{bmatrix}
1 & \Delta t\\
0 & 1
\end{bmatrix}
\otimes \mathbf{I}_3,
\qquad
\mathbf{B}=
\begin{bmatrix}
\frac{\Delta t^2}{2}\\
\Delta t
\end{bmatrix}
\otimes \mathbf{I}_3.
\end{equation}
Here $\mathbf{I}_3$ and $\otimes$ denote the $3\times3$ identity matrix and Kronecker product, respectively. With speed and acceleration limits $V_{\max}$ and $U_{\max}$,
\begin{equation}
\|\mathbf{v}(k)\| \le V_{\max}, \|\mathbf{u}(k)\| \le U_{\max}, p_z(k)=H,
\label{eq:mobility-accel}
\end{equation}
with fixed initial and final positions
\begin{equation}
\mathbf{p}(0)=\mathbf{p}_{I},
\qquad
\mathbf{p}(K)=\mathbf{p}_{F}.
\end{equation}
This motion model captures constrained UAV movement with safety restrictions.

\begin{table*}[!t]
\caption{Representative STL Service Specification Templates for Communication and System Requirements}
\label{tab:tasklib}
\centering
\scriptsize
\renewcommand{\arraystretch}{1.0}
\begin{tabular}{p{0.32\textwidth}p{0.25\textwidth}p{0.29\textwidth}}
\toprule
Specification template & STL formula & Interpretation \\
\midrule
Negate a specification &
$\neg\phi$ &
Negate an existing specification. \\

Combine two specifications &
$\phi_1 \wedge \phi_2$ &
Require two specifications jointly. \\

Maintain one specification until another holds &
$\phi_1 \U_{[t_1,t_2]} \phi_2$ &
Maintain $\phi_1$ until $\phi_2$ is achieved. \\

Deliver cumulative data to agent $n$ &
$\phi_n^{\mathrm{cum},[t_1,t_2]} := \F_{[t_1,t_2]}\mu_n^{\mathrm{a},[t_1,t_2]}$ &
Deliver the required data volume within the interval. \\

Meet per-slot throughput target for agent $n$ &
$\phi_n^{\mathrm{inst},[t_1,t_2]} := \G_{[t_1,t_2]}\mu_n^{\mathrm{i}}$ &
Keep the service rate above target. \\

Maintain rolling-window service for agent $n$ &
$\phi_n^{\mathrm{base},[t_1,t_2]} := \G_{[t_1,t_2-W_n+1]}\mu_n^{\mathrm{w}}$ &
Use every local window of $W_n$ slots. \\

Provide a high-rate service opportunity to agent $n$ &
$\phi_n^{\mathrm{peak},[t_1,t_2]} := \F_{[t_1,t_2]}\mu_n^{\mathrm{p}}$ &
Provide at least one high-rate opportunity. \\

Avoid no-fly zones &
$\phi^{\mathrm{safe},[t_1,t_2]} := \G_{[t_1,t_2]}\mu^{\mathrm{safe}}$ &
Keep the UAV outside all prescribed no-fly zones. \\

Respect mission energy budget &
$\phi^{\mathrm{eng},[t_1,t_2]} := \G_{[t_1,t_2]}\mu^{\mathrm{eng}}$ &
Keep cumulative mission energy below budget. \\
\bottomrule
\end{tabular}
\end{table*}

To capture both propulsion and communication costs, we use the following energy surrogate:
\begin{equation}
\begin{aligned}
e(k)
=
c_0\Delta t
+ c_v\|\mathbf{v}(k)\|^2\Delta t
+ \eta_p\sum_{n=1}^{N} q_n(k)\Delta t,
\end{aligned}
\label{eq:energy}
\end{equation}
where $c_0$, $c_v$, and $\eta_p$ denote the hovering power, velocity-power coefficient, and transmit-energy weight, respectively, and $E_{\mathrm{tot}}=\sum_{k=0}^{K-1}e(k)$ is the total mission energy.

\section{STL-Based Communication Service Specifications}
We map agent intents to UAV-executable STL specifications and quantify their satisfaction using smooth robustness.
\subsection{LLM-Enabled NL-to-STL Interpretation Interface and STL Fragment}
The LLM-enabled NL-to-STL interpretation interface connects agent-side service intents with the temporal service specification. Given the intent set $\{\mathcal{I}_n\}_{n=1}^{N}$ from embodied agents, the translator extracts structured semantic elements, including the target agent, service primitive, temporal interval, numerical threshold, and logical relation among requests. These structured elements are mapped to the communication-oriented STL templates listed in Table~\ref{tab:tasklib}, yielding an agent-side service specification $\Phi_{\mathrm{svc}}=\mathcal{T}_{\mathrm{LLM}}(\{\mathcal{I}_n\}_{n=1}^{N})$ within an admissible service-specification library. The UAV-executable specification is then written as
\begin{equation}
\Phi=\Phi_{\mathrm{svc}}\wedge\Phi_{\mathrm{sys}},
\end{equation}
where $\Phi_{\mathrm{svc}}$ is translated from agent-side communication intents and $\Phi_{\mathrm{sys}}$ collects system-level STL requirements such as safety and energy-budget constraints. The translator follows our previously proposed NL-to-STL translation method~\cite{ping2026llm}.

The output language of the translator is defined by the following STL fragment, which is constructed from atomic predicates $\mu$, negation, conjunction, and bounded temporal operators~\cite{maler2004monitoring,fainekos2009robustness}:
\begin{equation}
\makebox[\columnwidth][l]{\resizebox{0.96
\columnwidth}{!}{$\varphi ::= \text{true}\mid\mu\mid\neg\varphi\mid\varphi_1\wedge\varphi_2\mid\G_{[t_1,t_2]}\varphi\mid\F_{[t_1,t_2]}\varphi\mid\varphi_1\U_{[t_1,t_2]}\varphi_2$}}
\label{eq:stl-syntax}
\end{equation}
Here $\G_{[t_1,t_2]}\varphi$ requires $\varphi$ to hold throughout the relative interval $[k+t_1,k+t_2]$ when the formula is evaluated at time $k$, $\F_{[t_1,t_2]}\varphi$ requires $\varphi$ to hold at least once within that relative interval, and $\varphi_1\U_{[t_1,t_2]}\varphi_2$ requires $\varphi_1$ to hold until $\varphi_2$ becomes true during $[k+t_1,k+t_2]$.

\subsection{Service Predicates and Task Primitives}
To instantiate this fragment for communication service specifications submitted by agents, we define the communication-side and system-level guard functions
\begin{align}
g_n^{\mathrm{i}}(k) &:= \frac{R_n(k)}{R_n^{\mathrm{tar}}(k)} - 1, \\
g_n^{\mathrm{a},[t_1,t_2]}(k) &:= \frac{\sum_{i=t_1}^{k} s_n(i)}{D_n^{\mathrm{cum},[t_1,t_2]}} - 1, \\
g_n^{\mathrm{w}}(k) &:= \frac{\sum_{i=k}^{k+W_n-1} s_n(i)}{D_n^{\mathrm{win}}(k)} - 1, \\
g_n^{\mathrm{p}}(k) &:= \frac{R_n(k)}{R_n^{\mathrm{peak}}(k)} - 1, \\
g^{\mathrm{eng}}(k) &:= 1 - \frac{\sum_{i=0}^{k} e(i)}{E_{\mathrm{bud}}}.
\end{align}
The corresponding atomic predicates are $\mu_n^{\mathrm{i}}(k):=(g_n^{\mathrm{i}}(k)\ge 0)$, $\mu_n^{\mathrm{a},[t_1,t_2]}(k):=(g_n^{\mathrm{a},[t_1,t_2]}(k)\ge 0)$, $\mu_n^{\mathrm{w}}(k):=(g_n^{\mathrm{w}}(k)\ge 0)$, $\mu_n^{\mathrm{p}}(k):=(g_n^{\mathrm{p}}(k)\ge 0)$, and $\mu^{\mathrm{eng}}(k):=(g^{\mathrm{eng}}(k)\ge 0)$. Here $R_n^{\mathrm{tar}}(k)$, $D_n^{\mathrm{cum},[t_1,t_2]}$, $D_n^{\mathrm{win}}(k)$, $R_n^{\mathrm{peak}}(k)$, and $E_{\mathrm{bud}}$ denote the instantaneous-rate target, cumulative-service demand, rolling-window service requirement, peak-rate threshold, and mission energy budget, respectively.

These communication-side predicates can also be combined with conventional STL motion tasks. As an example, consider obstacle-avoidance safety. Since no-fly zones (NFZs) are defined on the horizontal map, let $\mathbf{p}_{xy}(k)=[p_x(k),p_y(k)]^{\trans}$ denote the horizontal projection of the UAV position. Then the corresponding safety guard function is
\begin{align}
g^{\mathrm{safe}}(k) &:= \min_{j\in\mathcal{J}}\left(\frac{\|\mathbf{p}_{xy}(k)-\mathbf{c}_j\|^2}{R_j^2}-1\right).
\end{align}
The associated atomic predicate is $\mu^{\mathrm{safe}}(k):=(g^{\mathrm{safe}}(k)\ge 0)$, where $\mathcal{J}$ denotes the index set of NFZs, $\mathbf{c}_j\in\mathbb{R}^2$ is the horizontal center of zone $j$, and $R_j$ is its effective exclusion radius. Table~\ref{tab:tasklib} lists representative logic templates for communication service specifications submitted by agents together with the safety and energy-budget task templates.

\subsection{Smooth STL Semantics}
We use a log-sum-exp smooth robustness surrogate for STL optimization~\cite{pant2017smooth,li2018policy}. For $M$ robustness arguments, the hard minimum and maximum operators are replaced by
\begin{align}
\smin(z_1,\ldots,z_M)
&:= -\frac{1}{\beta}\log\!\left(\sum_{i=1}^{M} e^{-\beta z_i}\right), \\
\smax(z_1,\ldots,z_M)
&:= \frac{1}{\beta}\log\!\left(\sum_{i=1}^{M} e^{\beta z_i}\right),
\end{align}
where $\beta>0$ controls the sharpness and $\xi=\{\xi(k)\}_{k=0}^{K}$ denotes the system and service signal trajectory. For the atomic predicate $\mu\equiv[g(\xi(k))\ge 0]$, the recursion starts with
\begin{equation}
\rho^{\mu}(\xi,k)=g(\xi(k)).
\end{equation}
The recursive robustness of $\neg$, $\wedge$, $\G$, $\F$, and $\U$ is obtained by replacing the corresponding hard operators with $\smin$ and $\smax$. We write $\rho(\Phi):=\rho^{\Phi}(\xi,0)$ for the smooth robustness of $\Phi$ at the initial time and use it as a differentiable service-requirement satisfaction metric. Exact satisfaction is certified afterward using hard STL semantics.

\section{STL-Robustness-Based Joint Trajectory and Resource Optimization}
We jointly optimize UAV trajectory and communication resources through alternating communication and control updates.
\subsection{Joint Optimization Problem Formulation}
The design variables are the stacked UAV state trajectory $\mathbf{x}:=\{\mathbf{x}(k)\}_{k=0}^{K}$, acceleration sequence $\mathbf{u}:=\{\mathbf{u}(k)\}_{k=0}^{K-1}$, resource fractions $\boldsymbol{\alpha}:=\{\alpha_n(k)\}$, and powers $\mathbf{q}:=\{q_n(k)\}$. The translated STL formula $\Phi$ combines agent-side communication service specifications with system-level STL requirements such as no-fly-zone avoidance and a mission energy budget. Since all of these requirements are expressed in the same STL language, their joint optimization based on smooth robustness is formulated as
\begin{equation}
\begin{aligned}[t]
\max_{\mathbf{x},\mathbf{u},\boldsymbol{\alpha},\mathbf{q}}\quad
& \rho\!\big(\Phi;\mathbf{x},\mathbf{u},\boldsymbol{\alpha},\mathbf{q}\big) \\
\text{s.t.}\quad
& \eqref{eq:resource_constraints}\text{--}\eqref{eq:rate},\ \eqref{eq:lti},\ \eqref{eq:mobility-accel}, \\
& \mathbf{p}(0)=\mathbf{p}_{I},\ \mathbf{p}(K)=\mathbf{p}_{F}
\end{aligned}
\raisetag{14pt}
\label{eq:joint_single}
\end{equation}
The objective maximizes the smooth robustness of the overall STL formula $\Phi$, so the communication, safety, and energy requirements are optimized within a unified STL framework. After solving \eqref{eq:joint_single}, the resulting policy is further evaluated offline using the exact STL robustness under hard minimum and maximum semantics. Under the standard STL robustness semantics, nonnegative exact robustness certifies satisfaction of the submitted specification.

\subsection{Communication-Control Decomposition and Alternating Optimization}
Problem \eqref{eq:joint_single} remains nonconvex because the exact OFDMA rate model in \eqref{eq:rate} couples the UAV state and communication variables through the position-dependent path loss. In addition, the smooth STL robustness is optimized over the resulting coupled trajectory-and-resource decision variables. We therefore solve it through full-slot alternating updates over the original variables $(\mathbf{x},\mathbf{u},\boldsymbol{\alpha},\mathbf{q})$. Let $\ell$ denote the outer alternating-optimization iteration index.

\textbf{1) Communication subproblem:}
For fixed state and control variables $(\mathbf{x}^{(\ell)},\mathbf{u}^{(\ell)})$, the path losses are fixed. The communication subproblem updates $\boldsymbol{\alpha}$ and $\mathbf{q}$ by solving
\begin{equation}
\begin{aligned}[t]
\max_{\boldsymbol{\alpha},\mathbf{q}}\quad
& \rho\!\big(\Phi;\mathbf{x}^{(\ell)},\mathbf{u}^{(\ell)},\boldsymbol{\alpha},\mathbf{q}\big) \\
\text{s.t.}\quad
& \eqref{eq:resource_constraints}\text{--}\eqref{eq:rate}.
\end{aligned}
\label{eq:comm_subprob}
\end{equation}
Relative to \eqref{eq:joint_single}, fixing $(\mathbf{x}^{(\ell)},\mathbf{u}^{(\ell)})$ removes the UAV dynamics, mobility, and terminal-position constraints from the decision space, leaving only the resource-allocation constraints and exact rate model for $(\boldsymbol{\alpha},\mathbf{q})$.

\textbf{2) Control subproblem:}
For fixed communication variables $(\boldsymbol{\alpha}^{(\ell+1)},\mathbf{q}^{(\ell+1)})$, we update the control variables under the original dynamics \eqref{eq:lti}. The control subproblem is written as
\begin{equation}
\begin{aligned}[t]
\max_{\mathbf{x},\mathbf{u}}\quad
& {\rho}\!\big(\Phi;\mathbf{x},\mathbf{u},
\boldsymbol{\alpha}^{(\ell+1)},\mathbf{q}^{(\ell+1)}\big) \\
\text{s.t.}\quad
& \eqref{eq:plos}\text{--}\eqref{eq:rate},\ \eqref{eq:lti},\ \eqref{eq:mobility-accel}, \\
& \mathbf{p}(0)=\mathbf{p}_{I},\ \mathbf{p}(K)=\mathbf{p}_{F}.
\end{aligned}
\label{eq:ctrl_subprob}
\end{equation}
Relative to \eqref{eq:joint_single}, fixing $(\boldsymbol{\alpha}^{(\ell+1)},\mathbf{q}^{(\ell+1)})$ removes the resource-allocation constraint set \eqref{eq:resource_constraints} from the decision space, while \eqref{eq:rate} is retained because the path loss still depends on the UAV position.

Each alternating subproblem is solved by a sequential least-squares programming (SLSQP) constrained optimizer initialized from the current iterate. Accepting only candidates that increase smooth robustness yields a nondecreasing sequence, although global optimality is not guaranteed. Iterations stop when the improvement is negligible or the preset cap is reached.
\begin{figure*}[!t]
\centering
\subfloat[Trajectory\label{fig:case1_traj}]{\includegraphics[width=0.31\textwidth,trim=0 0 0 10,clip]{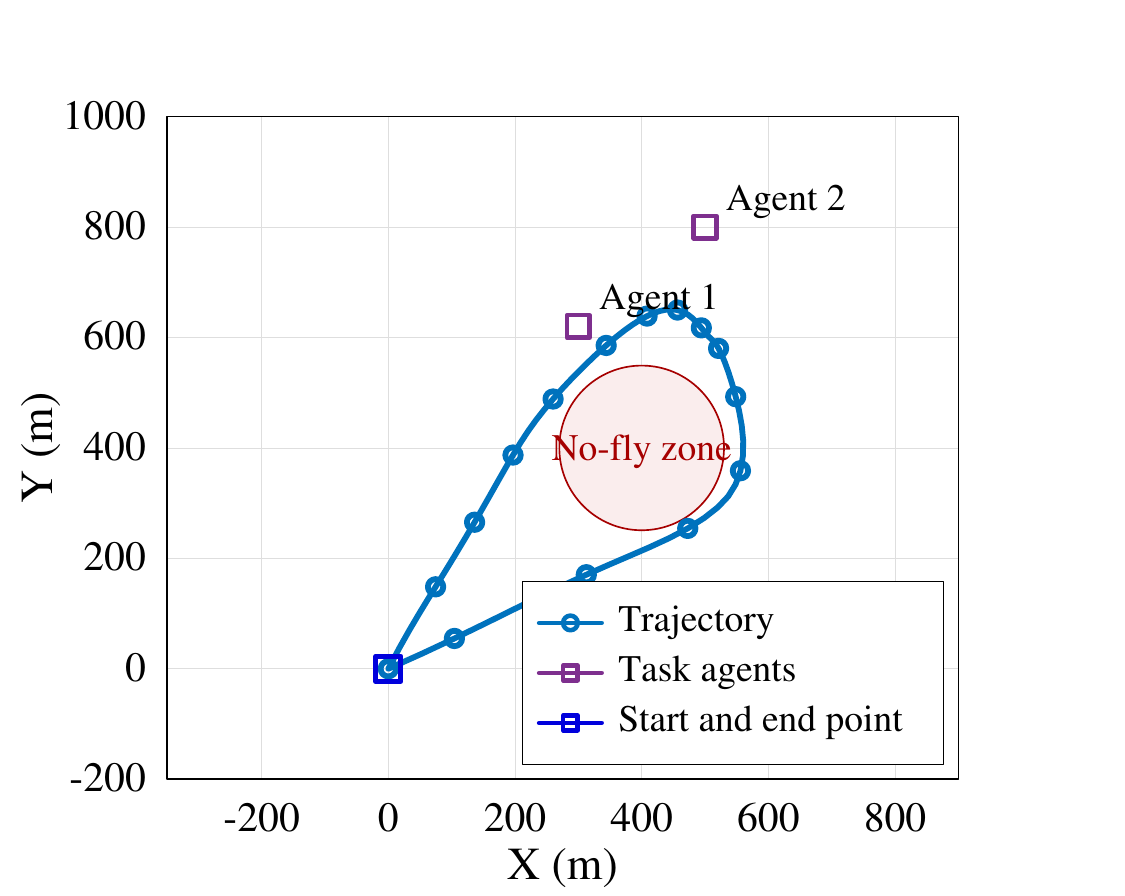}}
\hfill
\subfloat[Power and bandwidth\label{fig:case1_resource}]{\includegraphics[width=0.31\textwidth,trim=0 0 0 10,clip]{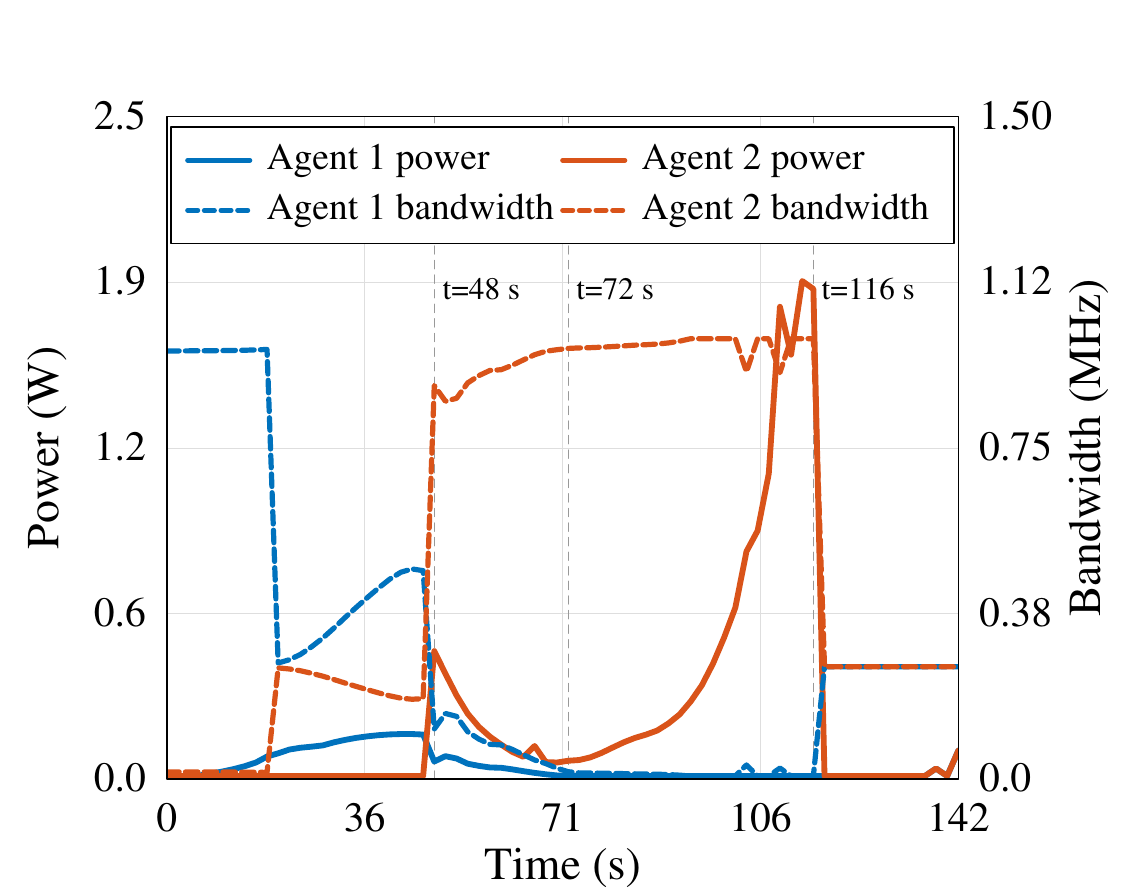}}
\hfill
\subfloat[Instantaneous throughput\label{fig:case1_rate}]{\includegraphics[width=0.31\textwidth,trim=0 0 0 10,clip]{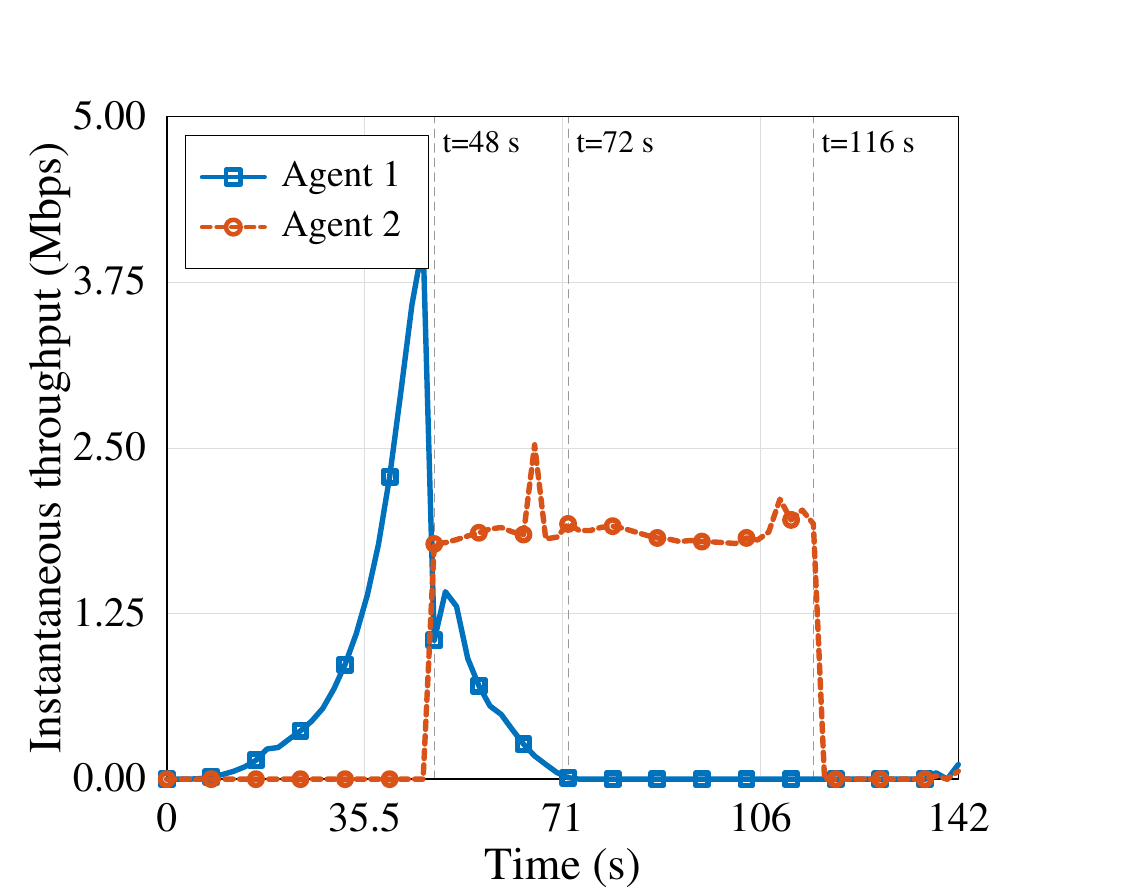}}
\caption{Case~1 under mission $\Phi^{(1)}$: trajectory, power and bandwidth allocation, and instantaneous throughput. The physical resource limits are $2\,\mathrm{W}$ and $1\,\mathrm{MHz}$; the plotted axes include headroom for the in-panel legend. Only task-relevant agents are shown.}
\label{fig:case1_panels}
\vspace{-18pt}
\end{figure*}

\begin{figure*}[!t]
\centering
\subfloat[Trajectory\label{fig:case2_traj}]{\includegraphics[width=0.31\textwidth,trim=0 0 0 10,clip]{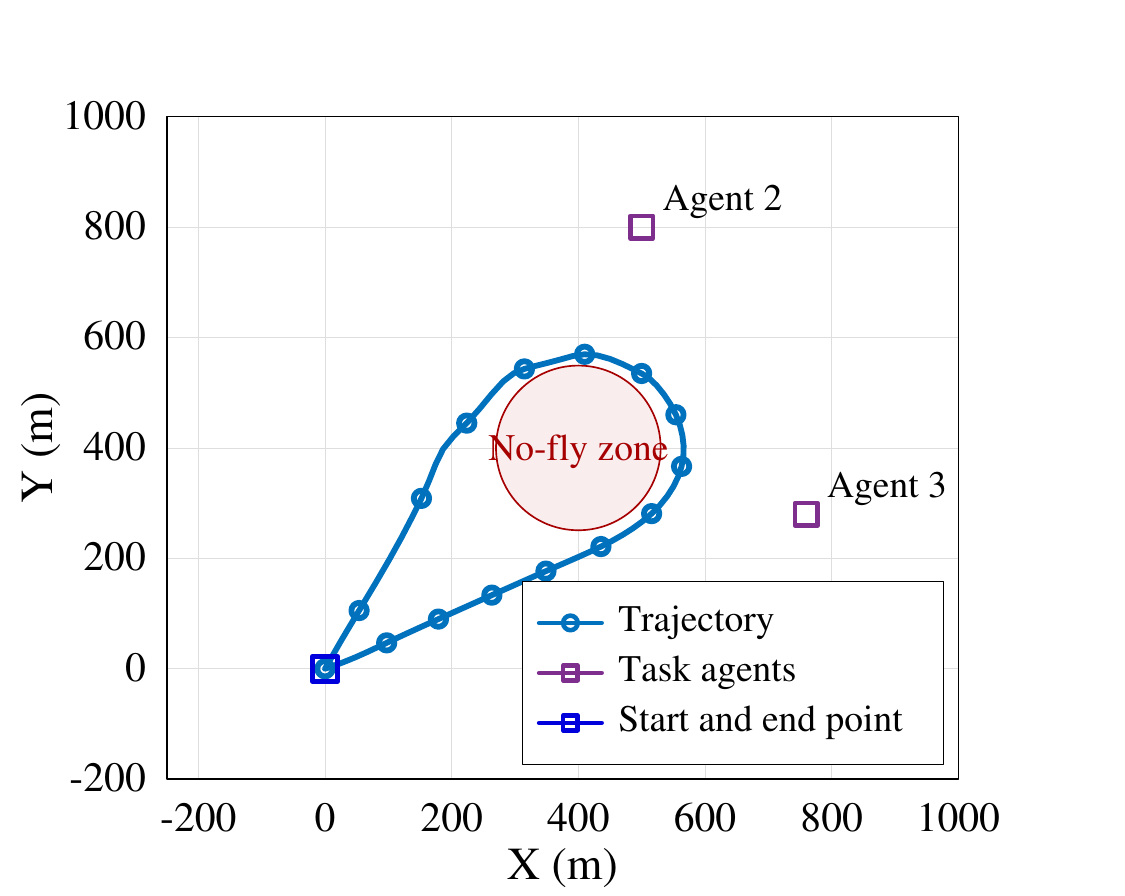}}
\hfill
\subfloat[Power and bandwidth\label{fig:case2_resource}]{\includegraphics[width=0.31\textwidth,trim=0 0 0 10,clip]{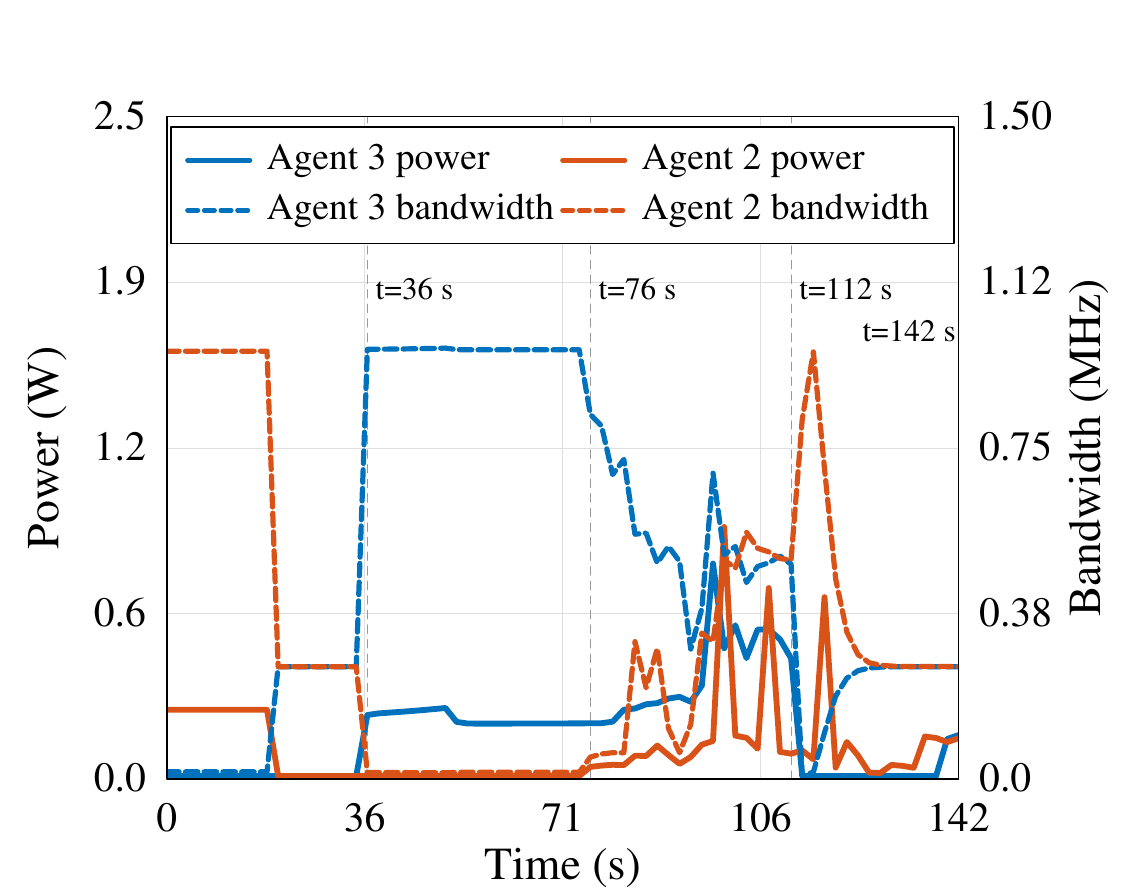}}
\hfill
\subfloat[Instantaneous throughput\label{fig:case2_rate}]{\includegraphics[width=0.31\textwidth,trim=0 0 0 10,clip]{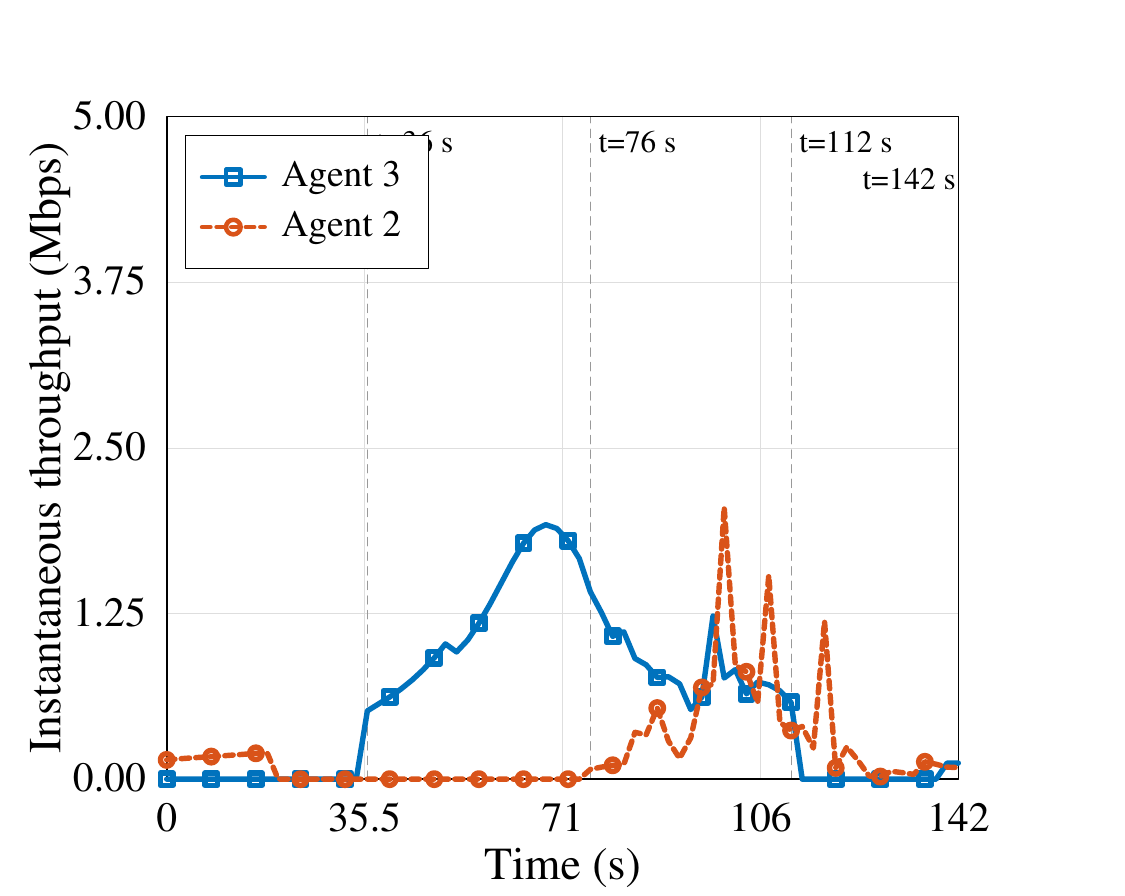}}
\caption{Case~2 under mission $\Phi^{(2)}$: trajectory, power and bandwidth allocation, and instantaneous throughput. The physical resource limits are $2\,\mathrm{W}$ and $1\,\mathrm{MHz}$; the plotted axes include headroom for the in-panel legend. Only task-relevant agents are shown.}
\label{fig:case2_panels}
\vspace{-18pt}
\end{figure*}

\begin{figure*}[!t]
\centering
\subfloat[Trajectory\label{fig:case3_traj}]{\includegraphics[width=0.31\textwidth,trim=0 0 0 10,clip]{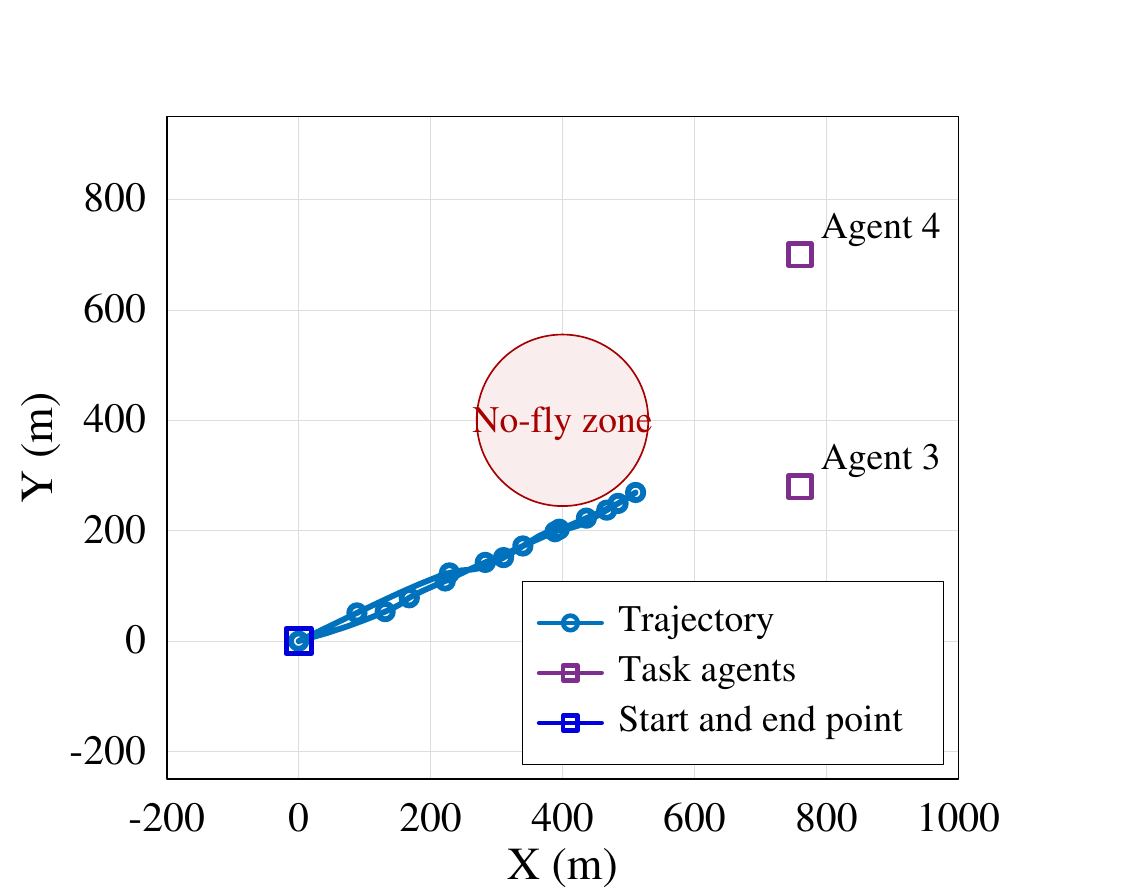}}
\hfill
\subfloat[Power and bandwidth\label{fig:case3_resource}]{\includegraphics[width=0.31\textwidth,trim=0 0 0 10,clip]{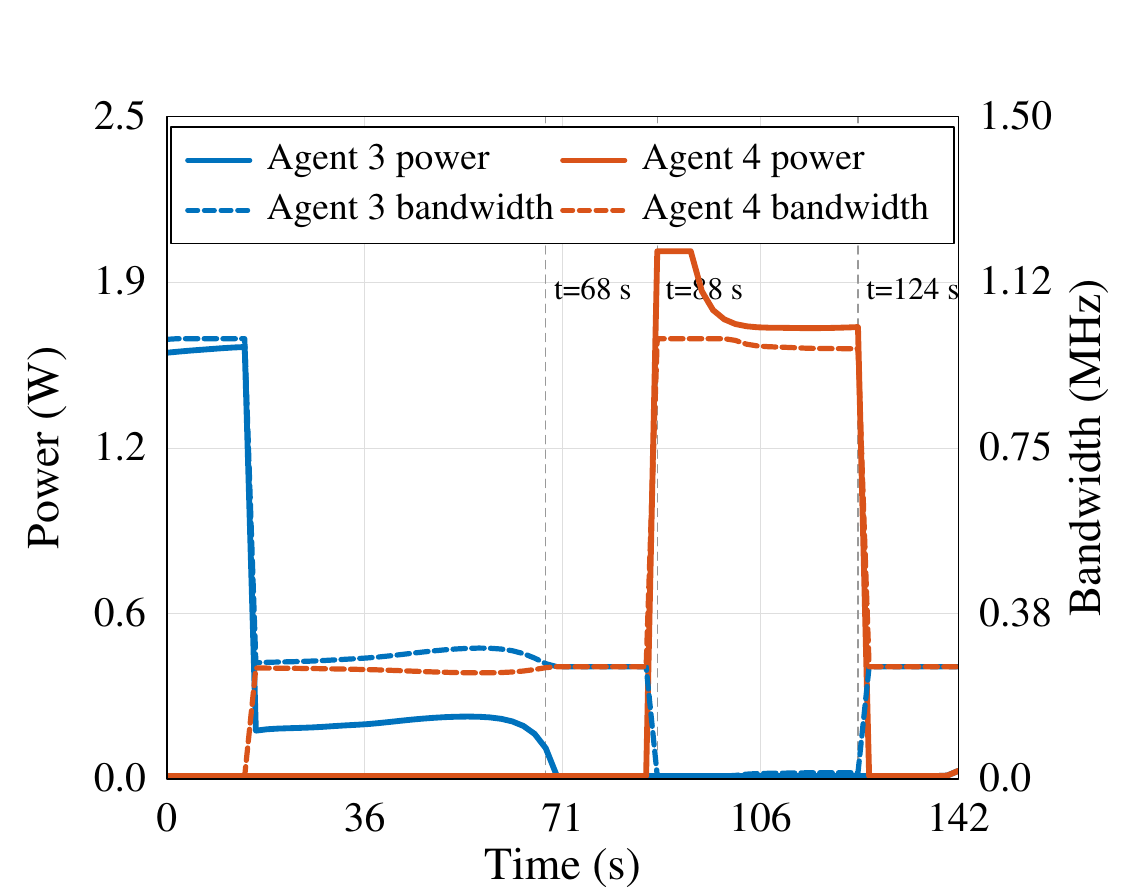}}
\hfill
\subfloat[Instantaneous throughput\label{fig:case3_rate}]{\includegraphics[width=0.31\textwidth,trim=0 0 0 10,clip]{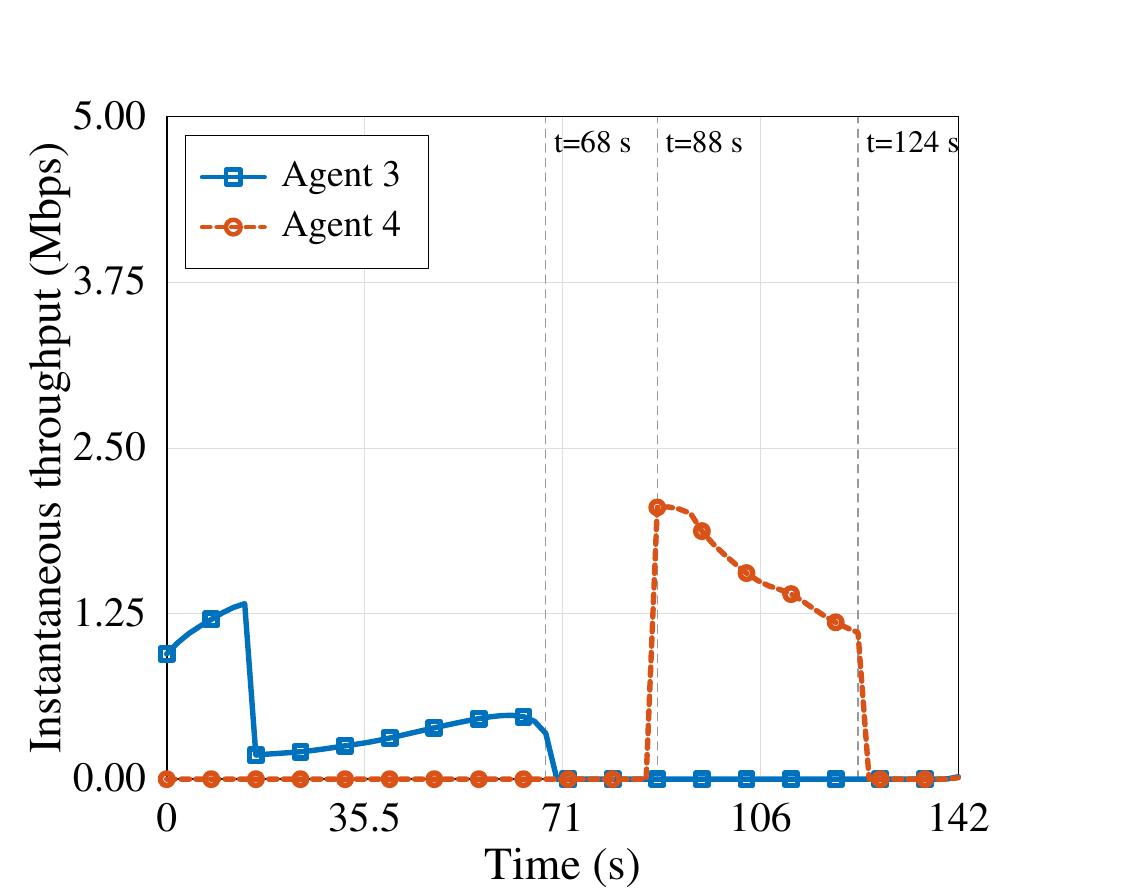}}
\caption{Case~3 under mission $\Phi^{(3)}$: trajectory, power and bandwidth allocation, and instantaneous throughput. The physical resource limits are $2\,\mathrm{W}$ and $1\,\mathrm{MHz}$; the plotted axes include headroom for the in-panel legend. Only task-relevant agents are shown.}
\label{fig:case3_panels}
\vspace{-3pt}
\end{figure*}

\begin{table}[h]
\caption{Simulation Parameters}
\label{tab:sim_params}
\centering
\scriptsize
\renewcommand{\arraystretch}{1.0}
\begin{tabular}{p{0.40\columnwidth}p{0.40\columnwidth}}
\toprule
Parameter & Value \\
\midrule
Bandwidth & $B=1\,\mathrm{MHz}$ \\
Maximum power & $P_{\max}=2\,\mathrm{W}$ \\
Carrier frequency & $f_c=2\,\mathrm{GHz}$ \\
Noise power spectral density & $N_0=-174\,\mathrm{dBm/Hz}$ \\
Receiver gain & $g_r=-30\,\mathrm{dB}$ \\
LoS/NLoS parameters & $a=9.61$, $b=0.16$ \\
LoS/NLoS excess losses & $\eta_{\mathrm{LoS}}=1\,\mathrm{dB}$, $\eta_{\mathrm{NLoS}}=20\,\mathrm{dB}$ \\
Maximum speed & $V_{\max}=30\,\mathrm{m/s}$ \\
Maximum acceleration & $U_{\max}=8\,\mathrm{m/s^2}$ \\
Hovering power & $c_0=15\,\mathrm{W}$ \\
Velocity-power coefficient & $c_v=0.045\,\mathrm{W}/(\mathrm{m/s})^2$ \\
Transmit-energy weight & $\eta_p=1$ \\
Energy budget & $E_{\mathrm{bud}}=4500\,\mathrm{J}$ \\
Smoothness parameter & $\beta=15$ \\
\bottomrule
\end{tabular}
\end{table}
\section{Numerical Results}

We evaluate three representative agent-side service intents, changing only the translated specification across cases. The service region is $[0,1000\,\mathrm{m}]\times[0,1000\,\mathrm{m}]\times[0,100\,\mathrm{m}]$, with $K=72$, $\Delta t=2\,\mathrm{s}$, $H=100\,\mathrm{m}$, and $\mathbf{p}_I=\mathbf{p}_F=(0,0,100)\,\mathrm{m}$. Agents~1--4 are located at $(300,620,0)\,\mathrm{m}$, $(500,800,0)\,\mathrm{m}$, $(760,280,0)\,\mathrm{m}$, and $(760,700,0)\,\mathrm{m}$, respectively; the NFZ has center $\mathbf{c}=(400,400)\,\mathrm{m}$ and radius $R_{\mathrm{NFZ}}=130\,\mathrm{m}$. The remaining communication and energy parameters are listed in Table~\ref{tab:sim_params}.

The three case studies correspond to representative NL communication service intent sets $\mathcal{I}^{(m)}=\{\mathcal{I}_n^{(m)}\}_{n=1}^{N}$, $m\in\{1,2,3\}$, from embodied agents. Each intent set is translated by the LLM-based interface into $\Phi_{\mathrm{svc}}^{(m)}=\mathcal{T}_{\mathrm{LLM}}(\mathcal{I}^{(m)})$. The common system-level STL requirement is $\Phi_{\mathrm{sys}}=\phi^{\mathrm{safe},[0,142\,\mathrm{s}]}\wedge\phi^{\mathrm{eng},[0,142\,\mathrm{s}]}$, which enforces NFZ avoidance and the mission energy budget. The UAV executes $\Phi^{(m)}=\Phi_{\mathrm{svc}}^{(m)}\wedge\Phi_{\mathrm{sys}}$. Since $\Delta t=2\,\mathrm{s}$, both the intents and the displayed case formulas are stated in seconds, while the optimizer uses the corresponding slot indices.

Case~1 includes $\mathcal{I}_1^{(1)}$: ``deliver $42\,\mathrm{Mbit}$ to agent~1 within the first $72\,\mathrm{s}$,'' and $\mathcal{I}_2^{(1)}$: ``keep a $1.15\,\mathrm{Mbps}$ link for agent~2 during $48$--$116\,\mathrm{s}$.'' The LLM translates them into
\begin{equation}
\Phi^{(1)}=\phi_1^{\mathrm{cum},[0,72\,\mathrm{s}]}\wedge\phi_2^{\mathrm{inst},[48,116\,\mathrm{s}]}\wedge\Phi_{\mathrm{sys}} .
\label{eq:case1_mission}
\end{equation}
As shown in Fig.~\ref{fig:case1_panels}, the UAV first moves toward agent~1 to build the cumulative service margin before the $72\,\mathrm{s}$ deadline. When the sustained-throughput requirement of agent~2 becomes active at $48\,\mathrm{s}$, the resource allocation starts shifting toward agent~2 and remains concentrated there until $116\,\mathrm{s}$. Thus, both motion and resources reflect the overlap between the early cumulative task and the later persistent service task.

Case~2 includes $\mathcal{I}_2^{(2)}$: ``deliver $18\,\mathrm{Mbit}$ to agent~2 during $76$--$142\,\mathrm{s}$,'' and $\mathcal{I}_3^{(2)}$: ``guarantee $7\,\mathrm{Mbit}$ for agent~3 in every $16\,\mathrm{s}$ window during $36$--$112\,\mathrm{s}$.'' The LLM translates them into
\begin{equation}
\Phi^{(2)}=\phi_2^{\mathrm{cum},[76,142\,\mathrm{s}]}\wedge\phi_3^{\mathrm{base},[36,112\,\mathrm{s}]}\wedge\Phi_{\mathrm{sys}} .
\label{eq:case2_mission}
\end{equation}
Fig.~\ref{fig:case2_panels} shows that the rolling-window service for agent~3 starts at $36\,\mathrm{s}$ and requires repeated support until $112\,\mathrm{s}$, while the cumulative task of agent~2 starts later at $76\,\mathrm{s}$. During the overlap from $76\,\mathrm{s}$ to $112\,\mathrm{s}$, the UAV follows an intermediate route and splits resources between the two task-relevant agents, instead of serving either task in isolation.

Case~3 includes $\mathcal{I}_3^{(3)}$: ``deliver $24\,\mathrm{Mbit}$ to agent~3 within the first $68\,\mathrm{s}$,'' and $\mathcal{I}_4^{(3)}$: ``create one $1.55\,\mathrm{Mbps}$ high-rate opportunity for agent~4 during $88$--$124\,\mathrm{s}$.'' The LLM translates them into
\begin{equation}
\Phi^{(3)}=\phi_3^{\mathrm{cum},[0,68\,\mathrm{s}]}\wedge\phi_4^{\mathrm{peak},[88,124\,\mathrm{s}]}\wedge\Phi_{\mathrm{sys}} .
\label{eq:case3_mission}
\end{equation}
Fig.~\ref{fig:case3_panels} shows that the UAV first supports the cumulative task of agent~3 before its $68\,\mathrm{s}$ deadline. After the peak-service window for agent~4 opens at $88\,\mathrm{s}$, the resource allocation rapidly concentrates on agent~4 to create one high-rate opportunity before $124\,\mathrm{s}$. Since this requirement is eventual rather than persistent, the UAV has more timing flexibility than in the sustained-service cases.

Table~\ref{tab:case_results} reports achieved versus required service, exact robustness, total energy, and the satisfaction ratio, which is the fraction of $100$ independent $20\,\mathrm{m}$ disk perturbations with nonnegative exact robustness under the fixed nominal policy without reoptimization.

\begin{table}[t]
\caption{Task Fulfillment and Performance by Case}
\label{tab:case_results}
\centering
\scriptsize
\renewcommand{\arraystretch}{1.02}
\setlength{\tabcolsep}{1.8pt}
\resizebox{\columnwidth}{!}{%
\begin{tabular}{@{}llccc@{}}
\toprule
Case & Service (achieved/required) & Exact $\rho$ & $E_{\mathrm{tot}}$ (J) & Sat. ratio \\
\midrule
Case 1 & $D_1$: $57.01/42\,\mathrm{Mbit}$; $\min R_2$: $1.78/1.15\,\mathrm{Mbps}$ & $0.233$ & $3449$ & $1.00$ \\
Case 2 & $D_2$: $26.61/18\,\mathrm{Mbit}$; $\min D_3^{16\,\mathrm{s}}$: $11.78/7\,\mathrm{Mbit}$ & $0.280$ & $3241$ & $1.00$ \\
Case 3 & $D_3$: $36.42/24\,\mathrm{Mbit}$; $\max R_4$: $2.05/1.55\,\mathrm{Mbps}$ & $0.326$ & $2844$ & $1.00$ \\
\bottomrule
\end{tabular}
}
\end{table}

Table~\ref{tab:case_results} confirms that all service targets are met: positive exact robustness and a satisfaction ratio of $1.00$ certify every tested deployment under hard STL semantics. The optimized smooth robustness values $(0.137,0.182,0.244)$ are positive and thus agree in sign with exact robustness, supporting the smooth surrogate for optimization. Energy is the limiting exact predicate in Cases~1 and 2, while peak rate is limiting in Case~3.

\section{Conclusion}
This paper developed an intent-aware UAV communication framework for embodied agents via LLM-enabled temporal service specifications. STL was introduced to express temporal service requirements and quantify their satisfaction, while an NL-to-STL translator and a communication-oriented STL task library connect agent-side intents with UAV resource optimization. We then optimized UAV trajectory and communication resources using smooth STL robustness. Numerical results demonstrated the effectiveness of the proposed framework under different translated service specifications. Future work will extend the framework to satisfy service requirements of more embodied agents and improve solver efficiency.

\section*{Acknowledgment}
This work was supported in part by the National Natural Science Foundation of China under Grant No. 62671201, in part by the National Natural Science Foundation of China under Grant No. 62501194, in part by Guangdong Basic and Applied Basic Research Foundation under Grant No. 2026A1515010212, in part by the China Postdoctoral Science Foundation under Grant No. GZC20252782, in part by the Shenzhen Science and Technology Program under Grant No. ZDYJ20251211121401002, in part by the Guangdong Provincial Key Laboratory (2024) under Grant No. 2024KSYS023, and also in part by Major Key Project of PCL under Grant No. PCL2024A07.

\bibliographystyle{IEEEtran}
\bibliography{reference}

\end{document}